# Claims Are Not Evidence: How the Grade of Evidence Shapes Repair, Learning and Monitoring in LLM Agent Systems

Oleg Grynets
*EPAM Systems*
McLean, Virginia, USA
oleg_grynets@epam.com

Vasyl Lyashkevych
*EPAM Systems*
Lviv, Ukraine
vasyl_lyashkevych@epam.com

Danylo Kovalchuk
*EPAM Systems*
Lviv, Ukraine
danylo_kovalchuk@epam.com

Dmytro Babarytskyi
*EPAM Systems*
Kharkiv, Ukraine
dmytro_babarytskyi@epam.com

Dmytro Koziuberda
*EPAM Systems*
Kyiv, Ukraine
dmytro_koziuberda@epam.com

Viktoriia Tsymbal
*EPAM Systems*
Lviv, Ukraine
viktoriia_tsymbal@epam.com

Fuad Huseynov
*EPAM Systems*
Dnipro, Ukraine
fuad_huseynov1@epam.com

Ivan Fedorchuk
*EPAM Systems*
Vinnytsia, Ukraine
ivan_fedorchuk@epam.com

Iryna Tsudzenko
*EPAM Systems*
Lviv, Ukraine
iryna_tsudzenko@epam.com

Roman Mysiuk
*EPAM Systems*
Lviv, Ukraine
roman_mysiuk@epam.com

***Abstract*—A migration agent may report success when PostgreSQL executes the converted code. However, Oracle might yield a different result for the same input data. This article examines how six studies on migrating from Oracle to PostgreSQL utilized existing data to refine code, select rules based on practical experience, and evaluate changes implemented via prompts. Three large language models (LLMs), acting as judges, reached the same conclusions regarding execution outcomes as the actual results in 28–35 out of 45 cases (for each model). In a separate experiment, feedback from the PostgreSQL enabled the agent to successfully complete 84 out of 87 transformations—compared to 71 successful outcomes on the first attempt. An agent that additionally analyzed its own errors and stored the results of this analysis in episodic memory completed 85 transformations, while consuming approximately 23% more tokens than when using feedback alone. Seven of the 28 retained rules originated in tests run only on PostgreSQL. Checks in the Oracle environment led to the removal of six rules and the revision of a seventh. Following a prompt update, the median number of accepted transformations—those yielding results that matched the original Oracle data—increased from 17 to 46 (out of 80 items in the development set), whereas for the 36 items in the held-out set, this indicator rose only from 10 to 11. A decline in reliability can be unnoticed if a distribution of success reports remains unchanged. Independent checks of a set of accepted results make it possible to detect such errors before the agent uses them again.**

***Keywords—LLM agents, database migration, differential testing, self-repair, self-learning, software monitoring***

## I. Introduction

A procedure in Oracle and its counterpart in PostgreSQL may both complete successfully but result could be allocated in different rows within a table. For a migration agent, the decision of whether to continue refining the procedure depends on what exactly is being verified in the test. Indeed, in some cases, successful execution may be sufficient while in others, further refinement—based on a comparison of the modified rows—might be required.

This decision has consequences that extend beyond the current conversion. By interpreting a successful test run as confirmation that a fix has worked, the agent might retain the corresponding rule for use in future tasks. Engineers might implement an updated prompt after observing performance improvements in files used during the development process. Once the agent begins operating in a real-world environment, the monitoring system must be capable of distinguishing between an intended change in behavior and an error.

Each decision relies on a specific data acquisition channel. A message about status describes the actions that the agent claims to have performed. An HTTP code records the outcome of the request. PostgreSQL script, a test written by the agent itself, and an LLM judge evaluate various aspects of the conversion. Release notes and aggregated scores provide additional context, while independent verification makes it possible to determine exactly what has changed in the database.

A previous study found that 10–22% of the conversions were accepted by the PostgreSQL system functioned incorrectly [1]. A separate analysis confirmed correct operation for 108 out of 216 examined units [2]. This difference is significant when an agent relies on an explanation from a "judge" as the basis for accepting code [2, Table XXXIX]. In the outreach pipeline, the share of unsupported success claims rose while HTTP requests continued to succeed [3, Sec. VIII-B]. An ontology can connect telemetry with domain knowledge in a monitoring dashboard [4].

A convenient criterion may encourage behavior that fails to withstand independent verification [5]. During the development phase, a key issue is the proportion of retained updates which have no proper justification. During the operational phase, the concern is the proportion of reported successful results which are refuted during verification. In both cases, the focus is on errors among positive outcomes. This conditional probability is captured by the False-Discovery Rate (FDR) for a given dataset and a corresponding verification method.

In the study, four research questions concern migration and the fifth uses earlier monitoring observations [3], [4] to examine the same issue after deployment.

**RQ1.** How closely does the evaluation of LLMs align with their actual performance, and to what degree is the success recorded in benchmarks driven by favorable assessments from model-judges?

**RQ2.** How many transformations are performed after receiving feedback on execution results? What is the value of the error analysis conducted by the agent itself, and how many additional tokens does it consume?

**RQ3.** Which cases of failed test results lead to the retention of rules? How much is the improvement achieved on files from the training set also observed on postponed files?

**RQ4.** Which comparisons remain valid when the records provide only summary values for each method, while results for paired observations are unavailable?

**RQ5.** Under what conditions might a monitor fail to detect errors in reports which indicate successful execution? How do the observations presented in [3] and [4] relate to these conditions?

The audit, proposed in this article, links each decision to the positive finding or verification upon which it was based, as well as to an independent source for reconciliation. Tracking the number of cases, covered by such a source, also makes it possible to detect errors that might otherwise go unnoticed. Table I uses this approach to decisions governing migration and monitoring processes.

An experiment with paired adjustment, in which both methods begin with identical conversion outcomes, allows for distinguishing between the benefits of performance-based feedback and the contribution of self-diagnostics conducted by the agent. Meanwhile, the research, focusing on rules and prompts, analyzes available data in situations where implemented changes may influence subsequent task performance.

In studies where only summary statistics are reported, the statistical analysis takes into account all possible combinations which are consistent with these statistics. This makes it possible to determine which conclusions depend on the missing observations. The proposed method for a test selection takes into account both its cost and the risk of an mistaken acceptance. The question regarding to practical effectiveness of the method remains still open.

## II. Related Work

**LLM judgement.** In open-ended tasks, the alignment between LLMs and human reviewers can approximate to the level of agreement found among humans [6]. The order of responses, their length, and the identity of the generating model can influence the answer [6]–[8]. In the context of code evaluation, the addition of test cases to the HumanEval benchmark, the errors were revealed that the original set had missed [9]. On held-out migration specifications, paired tests found no statistically significant difference in binary defect detection between any LLM judge and a baseline using only specification length [10]. This comparison utilizes executable code, with the consequences of the answers tracked through subsequent correction and training processes.

**Repair and diagnostics.** Performance feedback provides specific information regarding an unsuccessful attempt [11]. The "reflection" method [12] supplements this with a written description of the error, which the agent stores in its episodic memory. Iterative self-analysis allows for the improvement of a response without external verification [13], although under such conditions, models struggle to reliably correct reasoning errors [14]. Using the same PostgreSQL diagnostic data for both workflows makes it possible to evaluate the added value of a noted diagnosis.

**Learning from previous runs.** An agent can derive guidance for executing future tasks from its own execution history [15]. Research on experience transfer has revealed that a significant portion of the apparent advantage provided by memory can be attributed to the “leakage” of reference information [1]. In this paper, the term “*experience-derived rule*” is used to refer to a recommendation that an agent extracts from a previous session and applies in a similar situation. The analysis begins by examining the failed test outcome that led to the formulation of this rule, and then verifies whether the available data support the validity of such a diagnosis.

**Code conversion.** Neural translation systems [16] and LLMs [17] can introduce language-specific defects. Work on database migration encompasses fine-tuning [18], the usage of tokens [19], the degree to which specifications define the behavior of the executable [20], task dependencies [21], and the choice of agent structure [22]. The migration testbed also supports capability profiling [2]. SWE-bench evaluates the resulting software through execution [23]. For database migration, differential testing [24] offers a direct comparison by running both implementations on identical input data.

**Choice of a proxy.** Optimization can improve a proxy metric without guaranteeing a corresponding improvement in the desired outcome [5]. The presence of overlapping data in development and evaluation sets can also lead to blown performance estimates [25]. The comparison of prompts in Section VII-B leaves room for both explanations.

**Monitoring.** Dependencies and feedback loops complicate the operation of machine learning systems [26]. Criteria for evaluation of readiness for production deployment [27], checks for dataset shift [28], and methods for adapting to concept drift [29] address various aspects of this challenge. In previous works, covering nine use cases, the signals available to the monitoring system were considered separately from its final conclusion [3], [4].

**Statistical interpretation.** McNemar's test [30] utilizes divergent results from paired observations. Wilson intervals [31] describe the uncertainty of individual proportions, while the Holm procedure [32] is applied to three comparisons among LLM judges. In this context, the FDR denotes the conditional probability for an individual channel. In the case of multiple hypothesis testing, the standard definition refers to the expected proportion of false discoveries among the rejected hypotheses [33].

## III. Proposed Framework

### *A. Decisions, claims and channels*

The unit of analysis $u$ may represent a converted PL/SQL routine, a proposed repair, a rule, a prompt version, a production task or a release. Its status $Y(u) \in \{0, 1\}$ depends on the decision under review. For example, $Y(u) = 1$ means that a conversion behaves correctly or a rule gives sound guidance. Channel $c$ returns a verdict $C(u) \in \{0, 1\}$, with $C(u) = 1$ indicating acceptance or a claim of success.

The evidence levels L0–L4 in [2] and tiers G0–G3 in [1] determine the order of the channels. The strongest available reference, denoted by $g$, depends on the task. For migration, it compares Oracle and PostgreSQL on the same data. In a population with base rate $\pi = P(Y = 1)$, the probability of false acceptance is $\alpha_c = P(C = 1|Y = 0)$. False rejection has probability $\beta_c = P(C = 0|Y = 1)$. Among positive verdicts, the error probability is $P(Y = 0|C = 1)$.

Bayes’ rule gives:

$$FDR_c = \frac{\alpha_c(1-\pi)}{\alpha_c(1-\pi)+(1-\beta_c)\pi} \tag{1}$$

A decision depends solely on $c$ if $C(u)$ alone determines it. Table I identifies the reference for each decision and the errors it can reveal. The entry “n/a” indicates that the study supplied no corresponding evidence.

TABLE I. Evidence available for each decision, including the coverage and limitations of the reference check.

| Decision | Positive verdict $C = 1$ | Current check | Coverage of reference $g$ | Errors visible to $g$ | Section |
|---|---|---|---|---|---|
| Accept a migrated unit | unit ACCEPTED | Installation and execution in PostgreSQL, agent tests | 76 of 1,802 C1 pairs reached execution, 45 conclusive. C2 output available for 80 of 224 units. | Differences on test data. Silent routines escape the output check. | Sec. V, [1], [2] |
| Score a benchmark run | Exact match or approval after execution failure | Test database and GPT-4o | n/a on C4 | n/a | Sec. V-B |
| Stop a repair loop | Code runs or the judge accepts its meaning | PostgreSQL or GPT-4o, depending on loop | n/a | n/a | Sec. VI |
| Keep a diagnosis | Agent stores its diagnosis | Agent interprets the feedback | validator evidence, all 87 samples | execution errors only | Sec. VI-A |
| Admit a rule | Rule enters memory | Agent test in PostgreSQL | Oracle logs informative for 19 of 25 source units behind the flagged rules | Different output, exceptions or rows. Rule validity needs review. | Sec. VII-A |
| Adopt a prompt version | More acceptances on development files | harness status | Oracle output for 80 of 224 development units and 36 of 133 held-out units | Differences in printed output | Sec. VII-B |
| Classify a task or release | Success report, HTTP 200, notice or score | Agent, transport, release notes or monitor | Independent outcome audit [3], [4], coverage n/a | outcome-breaking errors only | Sec. IX |

### *B. Errors among admitted updates*

The learning process can retain a repair, revise a prompt or store a rule in memory. For any such update $u$, the judgment $C(u) = 1$ authorises retention, while $Y(u) = 1$ indicates that the evidence justifies the update. Incorrect acceptance occurs when an agent retains an unjustified update. Its impact on subsequent runs remains unmeasured.

**Proposition 1 (inheritance).** An update randomly selected from among the accepted ones by $c$ has probability $FDR_c$ of being incorrect. Assume that the accepted set contains both correct and incorrect updates. To reduce this probability, it is sufficient to satisfy any of the conditions listed below.

*Case (i).* A second check $g$, applied to updates that passed $c$, returns a positive result $G = 1$ more often for justified updates than for unjustified ones. In symbols,

$$P(G = 1|Y = 1, C = 1) > P(G = 1|Y = 0, C = 1). \tag{2}$$

A smaller overall $FDR_g$ alone gives no such guarantee.

*Case (ii).* The agent requires positive verdicts on all $k \geq 2$ readings of $c$. Conditional on $Y$, the readings are independent, with $0 < \pi < 1$ and $0 < \alpha_c < 1 - \beta_c$.

*Proof.* Equation (1) gives the error probability after the first acceptance. In case (i), the second check multiplies the odds of an error by

$$\frac{P(G=1|Y=0,C=1)}{P(G=1|Y=1,C=1)} < 1. \tag{3}$$

In case (ii), let $A_k$ denote the event that all $k$ readings are positive. Conditional independence gives $P(A_k|Y = 0) = \alpha_c^k$ and $P(A_k|Y = 1) = (1 - \beta_c)^k$. Hence,

$$P(Y = 0|A_k) = \frac{\alpha_c^k(1-\pi)}{\alpha_c^k(1-\pi)+(1-\beta_c)^k\pi}. \tag{4}$$

The corresponding odds satisfy:

$$\frac{P(Y=0|A_k)}{P(Y=1|A_k)} = \frac{1-\pi}{\pi}\left(\frac{\alpha_c}{1-\beta_c}\right)^k. \tag{5}$$

Each new positive reading lowers these odds since $0 < \frac{\alpha_c}{(1-\beta_c)} < 1$. If every reading gives the same result for each unit, repetition leaves the accepted set unchanged.

A deterministic test, when repeated with identical input data, may consistently reject the same correct conversion result. Similarly, an evaluator may repeatedly produce an error stemming from the way their query is formulated.

**Consequence 1 (selection by a proxy).** A process that selects prompts or strategies by their acceptance rate maximises:

$$P(C = 1) = \alpha_c + (1 - \alpha_c - \beta_c)\pi. \tag{6}$$

With common error rates across candidates and $\alpha_c + \beta_c < 1$, this expression increases with $\pi$. These conditions suffice to preserve the ranking by true performance. Other combinations may also preserve it.

For example, with $\beta_c = 0$, the pair $(\pi, \alpha_c) = (0.9, 0.1)$ gives an acceptance rate of 0.91. The pair $(0.5, 0.2)$ gives 0.60. An increase in the frequency of false acceptance alone does not necessarily lead to a change in the order. A reversal does occur for $(0.5, 0.6)$ and $(0.6, 0.1)$, whose acceptance rates reach 0.80 and 0.64, respectively. An agent can gain such an advantage by adapting to the judge preferences or development examples, or by creating code that installs successfully despite changes in behavior.

### *C. Limits of monitoring based on success claims*

A monitor can follow the success rate $S_c(t) = P(C = 1|t)$, HTTP responses, release notices or a score combining these signals. For the time window $t$, the Unbacked-Claim Ratio (UCR) measures the fraction of positive claims that lack confirmation.

$$UCR(t) = P(Y = 0|C = 1, t) = FDR_c(t). \quad (7)$$

**Proposition 2 (masking).** Let us consider a monitor that tracks the sequence of requests within each window and generates an alarm based only on this sequence. If the distribution of request sequences is identical for two periods, then for any fixed window size, the probability of the alarm being triggered according to a given rule will be the same in both periods. An independent check using $g$ may still detect a change in $UCR(t)$.

*Proof.* Let $X$ denote the observed sequence and $h(X)$ the alarm indicator. Both periods assign the same probability to the set of sequences for which $h(X) = 1$. Thus, the probabilities of the alarm triggering are the same.

Identical average success rates alone do not satisfy this premise. Failures might focus within a single period, whereas in another, they could occur at regular intervals. A monitoring system that tracks the sequence of requests is capable of detecting this distinction. Conversely, changes relating solely to deviations ($C = 0$) can leave the UCR unchanged. An audit of accepted results would miss such a change.

Equations (1) and (7) describe errors among retained updates and reported successes, respectively. Figure 1 shows where a reference check enters each process.

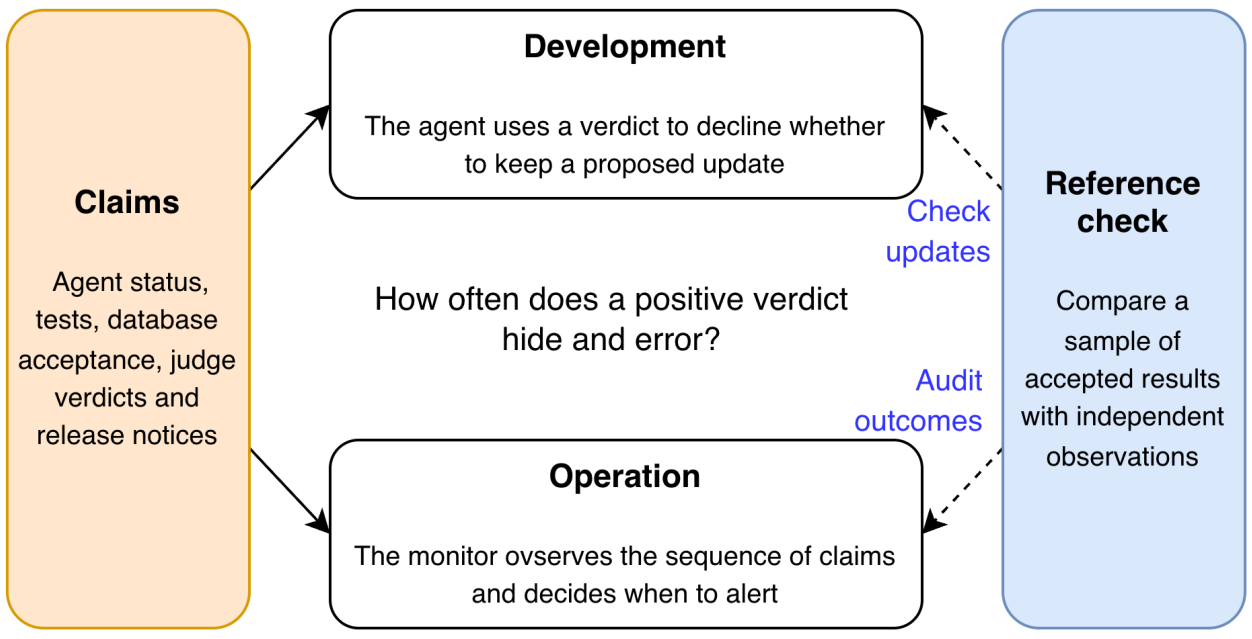

Fig. 1. For the claims channel $c$, the probability of error among positive verdicts is $P(Y = 0|C = 1)$. It describes unjustified updates during development, as well as claims made during operation that lack substantiation. Reference channel $g$ provides an independent check in both settings.

Failures and latency variations serve as additional evidence, provided the monitoring system records them separately. To evaluate the UCR metric itself, a sample of recorded successful operations—with independent verification of their outcomes—is required.

### *D. Choosing a reference check*

Differential execution requires a reproducible schema, suitable data and a run on each database engine. A sample of accepted conversions can therefore provide a more practical basis for estimation of $FDR_c$ than a full replay. The estimate relates to the population which represents the sample.

The proposed selection rule assigns the decision to the least costly channel whose upper confidence bound for the error rate falls below a specified tolerance. A permanent change in memory or a prompt requires a lower tolerance than an initial review followed by a more thorough verification. Future deployments will require validation of this rule.

Section VII-B illustrates a limit of this approach. In the query reports, eligibility metrics are missing for the subset with a comparable Oracle output, which precludes a numerical assessment against the tolerance. The retail example in Section IX illustrates a solution for which both metrics are available.

## IV. Systems, Data and Protocol

### *A. The migration agent and its validators*

The previous studies cover a family of agents that convert Oracle SQL and PL/SQL into SQL and PL/pgSQL for PostgreSQL. A LangGraph workflow runs a static check, installs the candidate in PostgreSQL 16 and executes scenarios that the agent generates. After a failure, the workflow either attempts a repair or refers the case for further review. The experimental environment adheres to the model routing and verification levels presented in [2]. The memory component utilizes the evidence gradations from [1]. Since the reports describe different experiments, comparisons between models are appropriate only within the context of the respective study.

The investigation extended over several experimental phases, during which the models, their configurations and the validation procedures varied according to the objectives of each experiment.

**Judge evaluation.** The evaluation involved gpt-4o-mini, gpt-5-mini and gpt-5, with a nominal temperature of zero. For the two reasoning models, the effective request parameters, reasoning effort and exact model snapshots remain uncertain.

**Benchmark and repair loops.** The experiments followed the conversion procedure described in [19]. GPT-4o served as the judge in both the token optimisation and self-repair experiments.

**Repair workflows.** The Claude Haiku 4.5 model was used to compare remediation strategies. This same model family also powered the specification-driven migration pipeline during the evaluation of computational costs.

**Rule extraction.** The migration agent employed DeepSeek-V4-Flash and DeepSeek-V4-Pro. The GPT-5 family of models extracted rules based on experience, with gpt-5-mini diagnosing the root causes of failures. Subsequently, Claude Opus 5 and Gemini 4 Argon analyzed these extracted rules and the evidence upon which they are based.

**Prompt evaluation.** The final score of the revised prompt, denoted as vF, was based on the model routing procedure established in [2].

Given the duration of the study and differences in experimental conditions, comparisons between models are limited to individual experiments.

## *B. Corpora*

Table II identifies the four corpora. C1 contains the most examples but offers relatively few opportunities for an independent check. Most pairs refer to masked production tables with unavailable schemas. Some candidates also fail to parse in PostgreSQL (Fig. 2).

TABLE II. Sources, size and reference data for the four migration corpora.

| Corpus | Content and source | Size | Reference available | Used in |
| --- | --- | --- | --- | --- |
| C1 | Paired Oracle and PostgreSQL units from examples and masked production code | see Fig. 2 | Replay on both engines where possible | Sec. V-A, Sec. VI-A |
| C2, depth | PL/SQL files from oracle-samples/oracle-db-examples, Oracle Free and the HR schema | 34 files, 216–224 units | Oracle logs [1], [2] | Sec. VII |
| C3, held-out | 13 further files from the same repository and 5 executable LiveSQL scripts | 18 files, 133 units | Oracle transcripts | Sec. VII-B |
| C4 | Oracle queries from practice. About 80% contain PL/SQL fragments that require surrounding code. | 100 queries | Sandbox database, then an LLM judge if execution fails | Sec. V-B, Sec. VI-B |

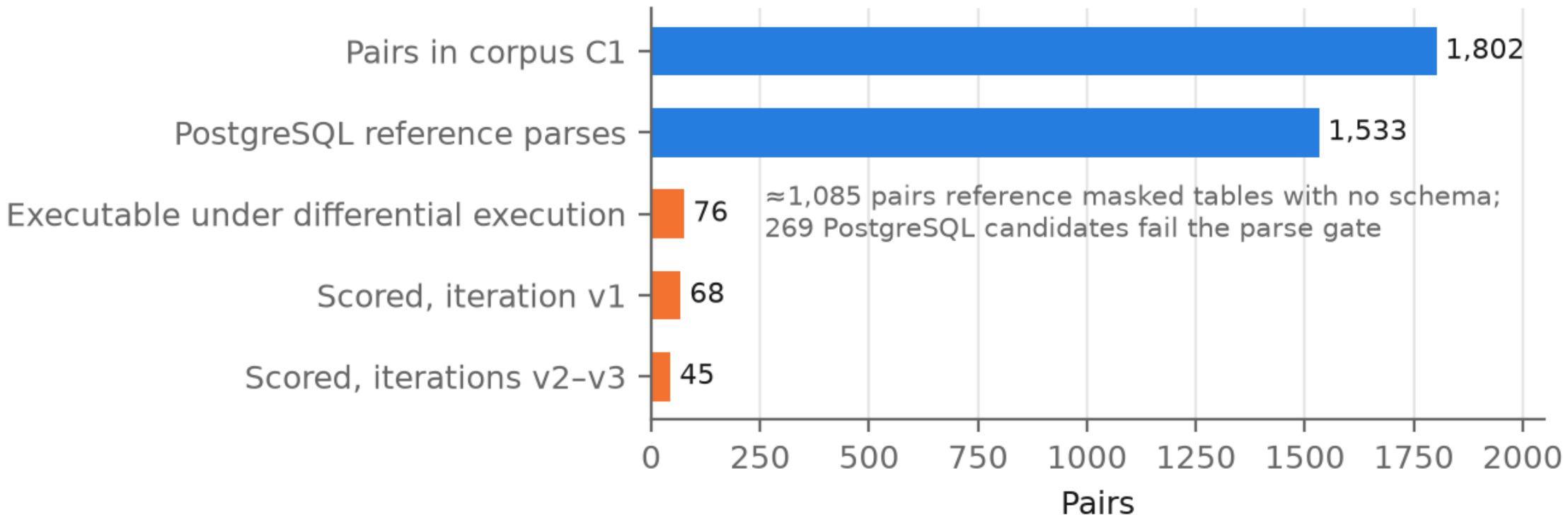

Fig. 2. Availability of reference evidence in C1, from parsing the PostgreSQL candidate to scoring a conclusive comparison.

## *C. The reference channel*

Differential execution [24] runs both engines using the same data. Oracle executes the original code, while PostgreSQL executes the converted code. Before comparing the results, the test system accounts for differences in the handling of empty strings and NULL values, date and number formats, row ordering, business logic and the case sensitivity of identifiers.

The nature of the comparison depends on the type of operator. A SELECT query returns a result set. For data manipulation operators, the testing mechanism verifies the number of rows and the content of the resulting table. In the case of schema changes, it checks the database system catalog. For subroutines, it invokes both implementations, passing them the test arguments.

The tool distinguishes between output differences and execution failures. It also tracks whether an execution failure affects the candidate, the original, or both. The final comparison excludes faulty originals and instances where both mechanisms fail for the same reason. The prompt comparison applies stricter criteria to blocks that produce output in the Oracle. The tool must accept the conversion, and the replay process must reproduce every printed line.

## *D. Statistical analysis*

The analysis reports 95% Wilson intervals for proportions [31] and uses the two-sided exact McNemar test for paired binary outcomes [30]. A paired Newcombe interval [34] describes the difference between repair methods in the main experiment. For the pilot, the absence of paired counts limits the analysis to approximate intervals for independent samples [35]. Differences between medians of run totals remain descriptive.

Suppose two methods succeed on $a$ and $b$ of the same $n$ units. If $k$ counts successes common to both methods, its feasible values satisfy

$$max(0, a + b - n) \leq k \leq min(a, b). \tag{8}$$

Each integer in this interval gives a pair of discordant counts, $a - k$ and $b - k$. Applying the exact test to each pair yields a range of possible $p$-values. A maximum below the chosen threshold establishes that the decision holds for every feasible pairing.

Sample-size calculations for paired comparisons assume independent units, a two-sided test at $\alpha = 0.05$ and power of 0.80. Units from one file can share dependencies. Thus, file-level analysis involves resampling entire files, in which associated pairs of decisions remain together. Multiple runs for the same unit do not create additional independent units.

The supplementary script reproduces the calculations in Table VIII and the planning calculations in Appendix A from the reported totals.

# V. RQ1 — Agreement Between Evidence Channels

## *A. Comparing LLM verdicts with execution*

Three OpenAI models evaluated the C1 pairs. The first, gpt-4o-mini, operates without a separate reasoning mode. The other two, gpt-5 and gpt-5-mini, are reasoning models. Each received the original and converted SQL without schema details and returned PASS or FAIL in a single call.

Figure 2 illustrates the case selection process. Out of 76 pairs that yielded different execution results, 68 had a usable original version from the Oracle. Throughout the three evaluation stages, the judgment of all models remained unchanged—only the matching criteria and reference labels varied.

In the first version (v1), the failure of both engines was classified as a conversion defect. In 23 instances, both engines failed for the same reason. After excluding these ambiguous comparisons, 45 pairs remained for the second version (v2).

An examination of the comparison tool revealed another issue. The tool interpreted differences in view metadata—specifically regarding the permissibility of NULL values and the use of “varchar(N)” or “text” types—as evidence of behavioral differences. Correcting this comparison mechanism in version 3 resulted in three test results changing from “FAIL” to “PASS”. No results changed in the opposite direction.

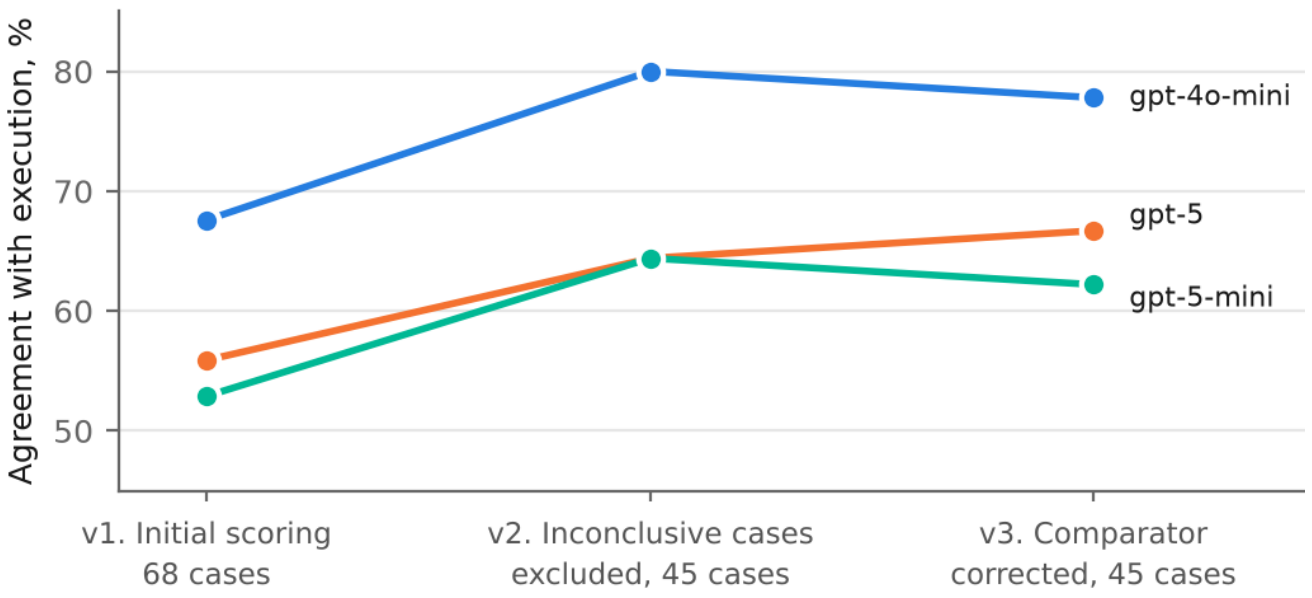

Fig. 3. Agreement with execution for the initial comparison ($n = 68$) and both revised comparisons ($n = 45$). The model verdicts remain fixed.

On the final 45 pairs, gpt-4o-mini agreed with execution in 35 cases, gpt-5 in 30 and gpt-5-mini in 28 (Fig. 3). The upper Wilson limit for the highest agreement was 87.5%. Each judge rejected between 9 and 12 candidates that ran correctly and approved between 1 and 5 that failed the reference check. The first count records a judge approval after a reference failure (Table III). The second records a rejection after a reference pass. Figure 3 gives the sample sizes. Although gpt-4o-mini led all three scoring passes, the cost figures in Table IV cover different workloads and cannot establish the cost per comparable case.

TABLE III. Judge errors by scoring pass.

| Judge | v1 | v2 | v3 |
|---|---|---|---|
| gpt-4o-mini | 15 / 7 | 2 / 7 | 1 / 9 |
| gpt-5 | 20 / 10 | 6 / 10 | 4 / 11 |
| gpt-5-mini | 22 / 10 | 6 / 10 | 5 / 12 |

The comparison tool itself is one of the factors explaining instances that appear to be evaluator errors. For the “gpt-4o-mini” model, excluding cases where a definitive conclusion could not be reached reduced the number of potential false positives from 15 to 2. Adjusting the metadata verification process further lowered this figure to 1. Had all 15 discrepancies been classified as defects, the errors would have been unjustifiably attributed to the transformations themselves.

Moreover, the aggregate figures do not allow for the creation of a reliable ranking. For 35 versus 30 agreements on the same 45 pairs, the exact two-sided McNemar $p$-value ranges from 0.0625 to 0.4244. In the case of 35 versus 28, this range is from 0.015625 to 0.2478. The latter result depends on which specific cases both judges classified correctly (Table VIII).

All three judges rejected more correct candidates than they accepted incorrect ones in v3. Computing the conditional rates $\alpha_c$ and $\beta_c$ would require separate totals for reference failures and passes. Even the observed counts give reason to check a rejection before treating it as a training example.

### *B. The judge’s share of benchmark successes*

Within the C4 framework, 12 prompt-engineering strategies were applied to the same 100 queries. An exact match within the generated test database was counted as a success. In cases where execution failed, GPT-4o could still validate the result if it deemed it equivalent. Approximately 80% of the queries consisted of fragments that could not be executed independently, which is why this specific evaluation method was chosen.

Hybrid scores are derived from the June 2026 execution report and the corresponding data files. The “Semantic Match” metric, described in [19], employs a different benchmark: the generated code is compared against a PostgreSQL implementation using abstract syntax trees or expert evaluation.

Figure 4 separates the two sources of credit in the reported “real success” measure. Depending on the strategy, execution yielded 4–12 exact matches per 100 queries and the judge added 11–53 approvals. Judge approvals accounted for 73–85% of credited successes across strategies and 80.7% overall.

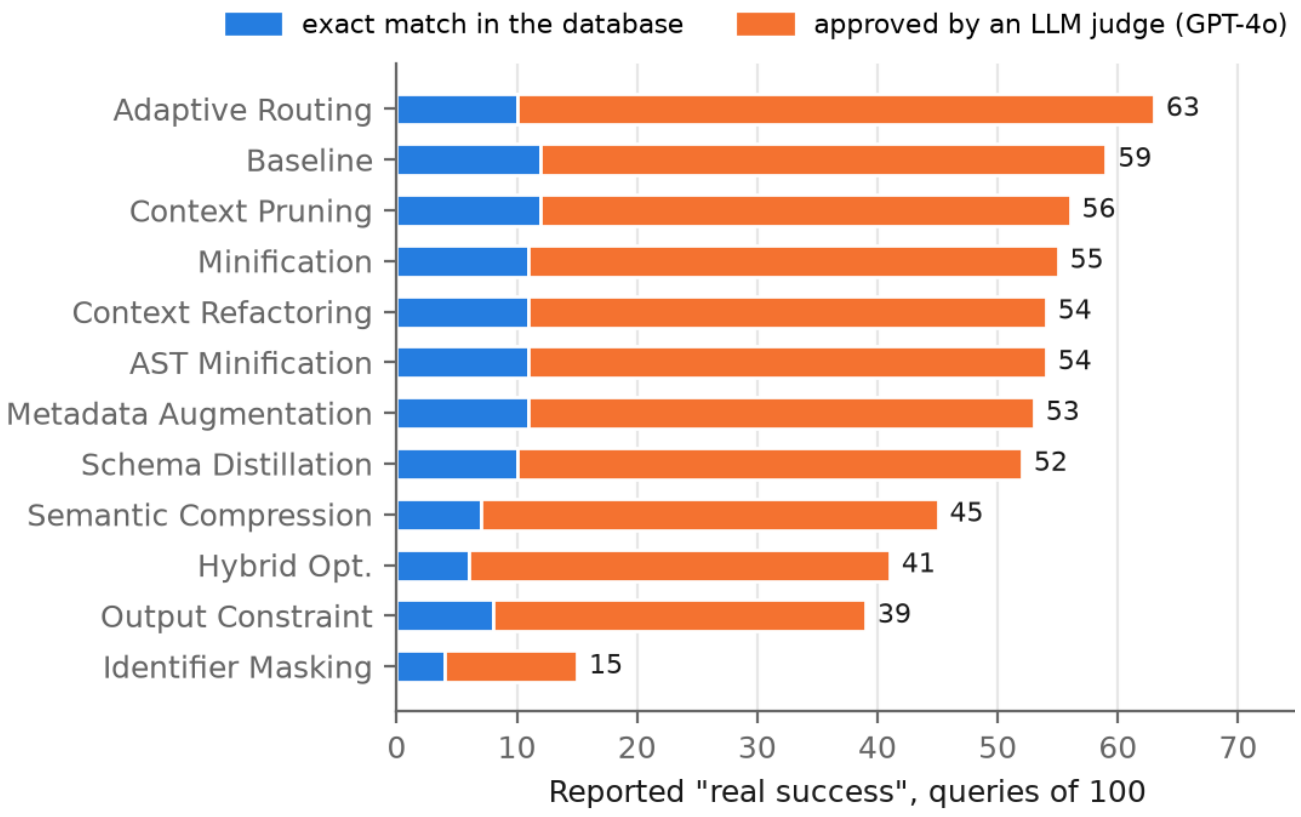

Fig. 4. Sources of credit for each prompt strategy on the same 100 queries. Blue denotes an exact database match and orange denotes approval by GPT-4o.

The “judge share” metric determines the level to which the reference dataset depends on the decisions made by the judge. The discrepancy metrics in the C1 dataset relate to other models and different source code. Evaluating the ranking on the C4 dataset would require an independent verification of the transformations that the GPT-4o model approved for this dataset.

## VI. RQ2 — Execution Feedback and Repair

### *A. What does the agent’s own diagnosis add?*

The experiment compared three ways of handling the same initial C1 conversion. A conversion passed if PostgreSQL executed it successfully, corresponding to level L2 in [2, Table IV]. This criterion leaves equivalence with Oracle open.

**One-shot** uses the first candidate without repair. **Feedback Retry** returns SQLFluff diagnostics, the PostgreSQL execution result and the SQLSTATE code to the agent. **Reflexion** [12] adds a written analysis of the error, which the agent stores in episodic memory before retrying.

The workflow used claude-haiku-4-5, allowed up to three attempts and provided space for one memory entry. Each candidate ran in a fresh PostgreSQL 16 container.

A stratified draw with a fixed seed yielded 210 previously unseen pairs. The PostgreSQL reference ran locally for 87 of them (41.4%, 95% Wilson interval 35.0–48.2%). The eligible set contained 70 small, 15 medium and 2 large examples.

Both repair methods started from the same initial conversion for each example, allowing a paired comparison of execution outcomes. Figure 5 presents the proportion of conversions that PostgreSQL executed successfully. Figure 6 complements these results by showing the token consumption associated with each workflow.

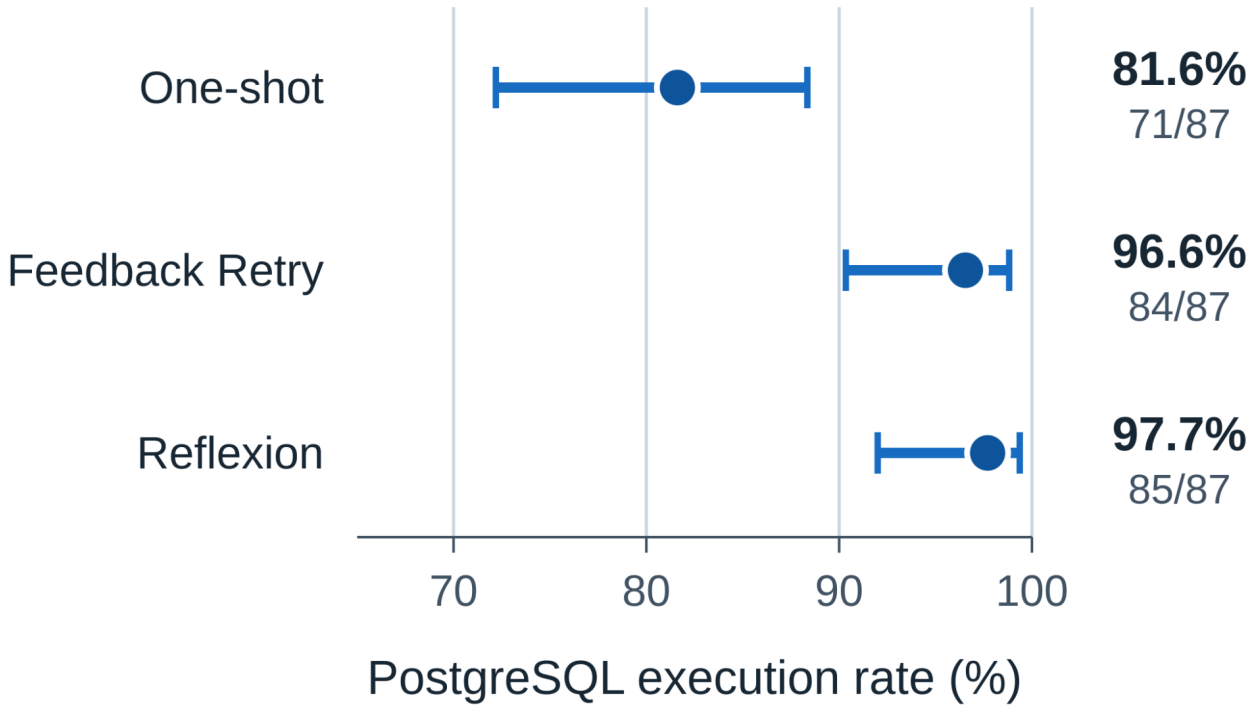

Fig. 5. PostgreSQL execution rates for three repair workflows across 87 paired examples with 95% Wilson confidence intervals.

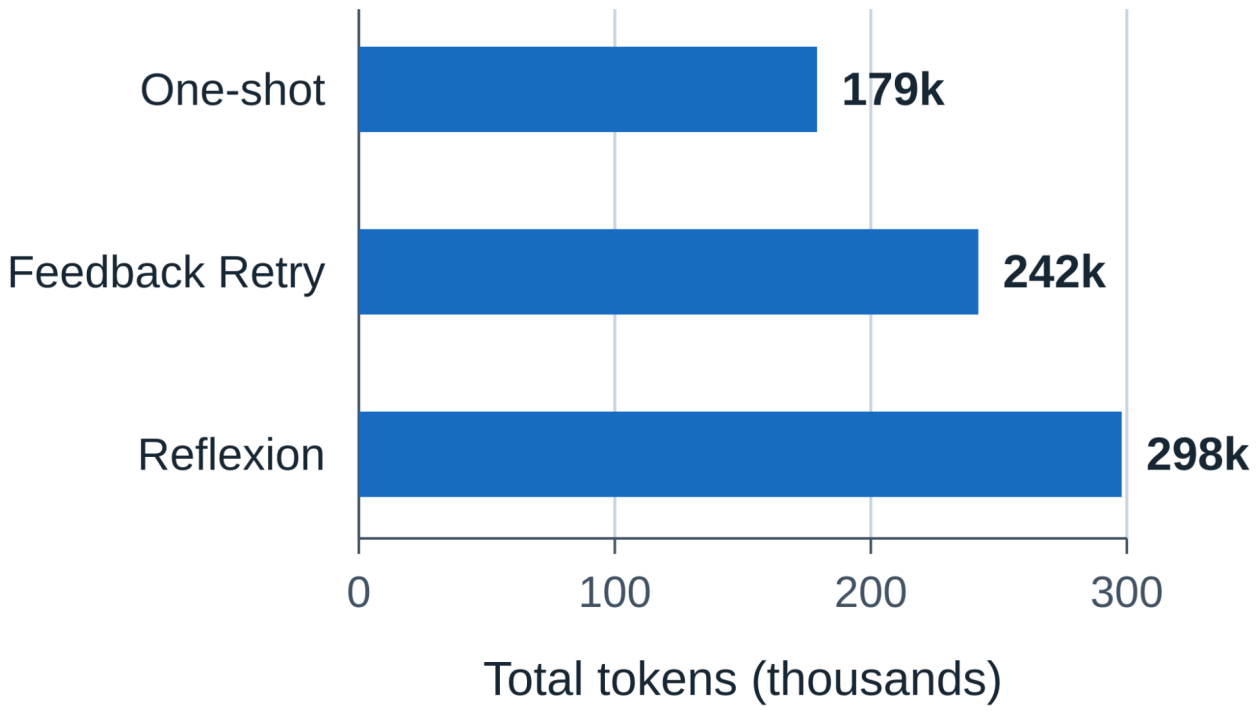

Fig. 6. Total token consumption of the three repair workflows across 87 paired conversions.

PostgreSQL ran 71 of the 87 initial conversions. Feedback Retry repaired 13 failures and preserved every initial success, bringing the total to 84. The gain of 14.9 percentage points corresponds to an exact McNemar result of $p = 2.4 \times 10^{-4}$. Reflexion reached 85 successes, with $p = 1.2 \times 10^{-4}$ against One-shot.

A difference of one successful outcome between the correction methods masks five changes in the final results. Three successful conversions occurred solely due to the Reflexion method, while two occurred solely due to Feedback Retry. The difference in paired outcomes was 1.1 percentage points (95% confidence interval: −5.0 to +7.6 points; $p = 1.0$). This interval allows for both a deterioration and an improvement in the result. It confirms neither the superiority nor the equivalence of the methods. The Reflexion method consumed 22.86% more tokens and required 20 additional calls.

In both cases where the “Feedback Retry” method succeeded but “Reflexion” failed, the agent proposed modifying the function or procedure declaration. The diagnostic message provided no basis for such a change. The experiment did not track the consequences of reusing this diagnostic data in subsequent tasks.

In a previous study, 20 scenarios from each of three size groups were used. In two repeated runs, the Reflexion approach outperformed the “Feedback Retry” method by 10.0 and 8.3 percentage points. Figure 7 presents these estimates alongside the result for 87 paired examples.

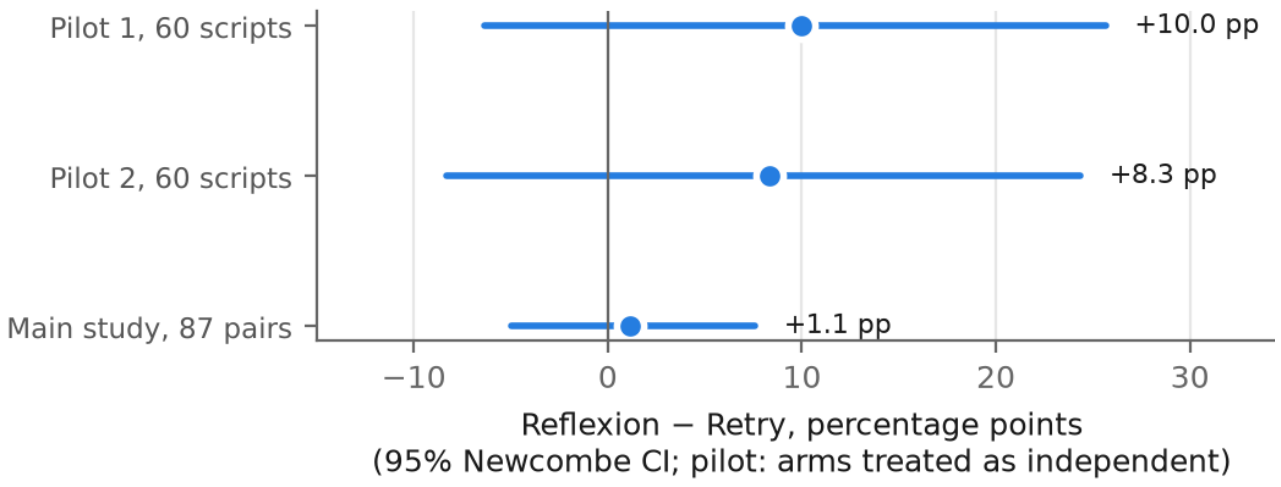

Fig. 7. Differences in pass rates with 95% Newcombe intervals. The main study ($n = 87$) uses paired outcomes. Each pilot ($n = 60$) uses an independent-sample approximation because the reports omit the pairings.

In a separate small pilot, the workflow used assertions about expected behaviour as feedback. The few available test fixtures could establish feasibility but could not quantify semantic equivalence.

### B. *Syntax and semantic checks during repair*

The C4 experiment compared three configurations on 100 queries (Fig. 8). Without repair, 59 candidates compiled and the judge approved 47. Adding a syntax check raised these counts to 72 and 49. With the additional semantic check, 71 candidates compiled and the judge approved 73.

Comparing 73 approvals with 49 gives exact McNemar results between $1.19 \times 10^{-7}$ and 0.0088. Every pairing consistent with the totals meets the unadjusted criterion $p < 0.05$.

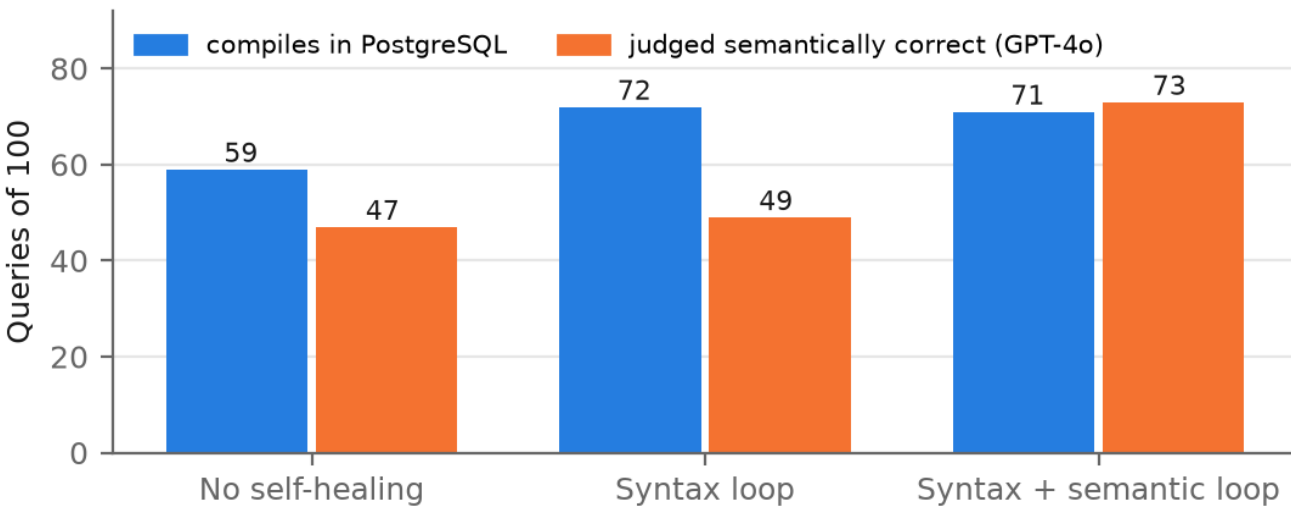

Fig. 8. Compilation and GPT-4o approvals for 100 C4 queries under three repair configurations.

PostgreSQL verifies whether a candidate compiles. GPT-4o evaluates the apparent content of the code. Thus, an increase of 24 approvals reflects the “judge’s” reaction to the implemented fixes. No independent reproduction using an “oracle” made it possible to determine whether these 24 additional approvals indicated a change in behavior.

### C. *Cost of validation*

In a specification-driven workflow, three agents processed 125 Oracle files using the “claude-haiku-4-5” model. The validation agent—which performed an average of 1.64 retries per file—accounted for 46.5% of the costs, representing the largest share among the three agents (Table IV). Its checks concluded during the execution phase in PostgreSQL.

TABLE IV. Reported costs of model calls, validation, rule extraction and prompt evaluation in USD.

| Item | Cost | Study |
| --- | --- | --- |
| gpt-4o-mini judge, all three scorings of C1 | About $0.47 | Sec. V-A |
| gpt-5-mini judge, small subset | About $0.46 | Sec. V-A |
| gpt-5 judge, small subset | About $2.30 | Sec. V-A |
| Estimated cost for a reasoning judge on C1 | $6–85 | Sec. V-A |
| Mean cost per file across 125 files, specification-driven workflow | $0.156 (batches $0.072–0.262) | Sec. VI-C |
| — validation agent per file | $0.072 (46.5% of spend) | Sec. VI-C |
| — specification agent per file | $0.050 (32.3%) | Sec. VI-C |
| — migration agent per file | $0.033 (21.2%) | Sec. VI-C |
| C2 trace for extracting rules from 216 units | $0.99 initially, $1.13 on repeat | Sec. VII-A |
| Rule extraction from scratch / replay from cache | About $0.35 / $0 | Sec. VII-A |
| Oracle-grounded gates | $0.013 | Sec. VII-A |
| Development run with P0 / vF | $0.40–0.44 / $2.2–2.4 | Sec. VII-B |
| Held-out run with P0 / vF | $0.16 / $1.35 | Sec. VII-B |

Comparing behavior across both engines also entails the cost of performing a check using an oracle (Oracle run). Section X examines which of the permissible transformations require such an additional check.

## VII. RQ3 — Experience-Derived Rule Selection and Prompt Evaluation

### *A. From execution traces to reusable rules*

The data extraction study utilized a trace from a single C2 execution run, comprising 216 units. Due to a malfunction within the agent itself, one unit was excluded from further analysis. Operating in an autonomous mode, the system classified each episode, grouped failures based on their signatures, and compared the attempted action against the resulting outcome. Subsequently, it synthesized a diagnosis in the form of a potential rule, verified this rule, and saved the selected recommendations.

Each diagnosis was based on three votes from gpt-5-mini. The resulting records contained examples in the agent-knowledge format, as well as the results of automated checks of the proposed rules.

The labels were provided by two sources. T0 contained the agent’s own solution. T1 employed independent tools to execute the original Oracle file and its transformed version, comparing the output strings, exceptions, and table contents.

Claude Opus 5 and Gemini 4 Argon analyzed 70 cases without access to the answer keys. The conversions and rules were developed by other model families. In nine instances where expert opinions diverged, the study author adopted the decision rendered by Claude Opus 5.

A test that expects normal completion may report a failure, even if both implementations correctly throw the same exception. Running such a test solely within a PostgreSQL environment prevents the agent from observing that Oracle behaves identically.

Seven of the 28 retained rules originated in tests run only on PostgreSQL (25.0%, 95% Wilson interval 12.7–43.4%). Both reviewers linked these failures to the tests. This conclusion calls into question the source of this rule. To determine whether the recommendation itself is flawed, a separate check is required (Fig. 9).

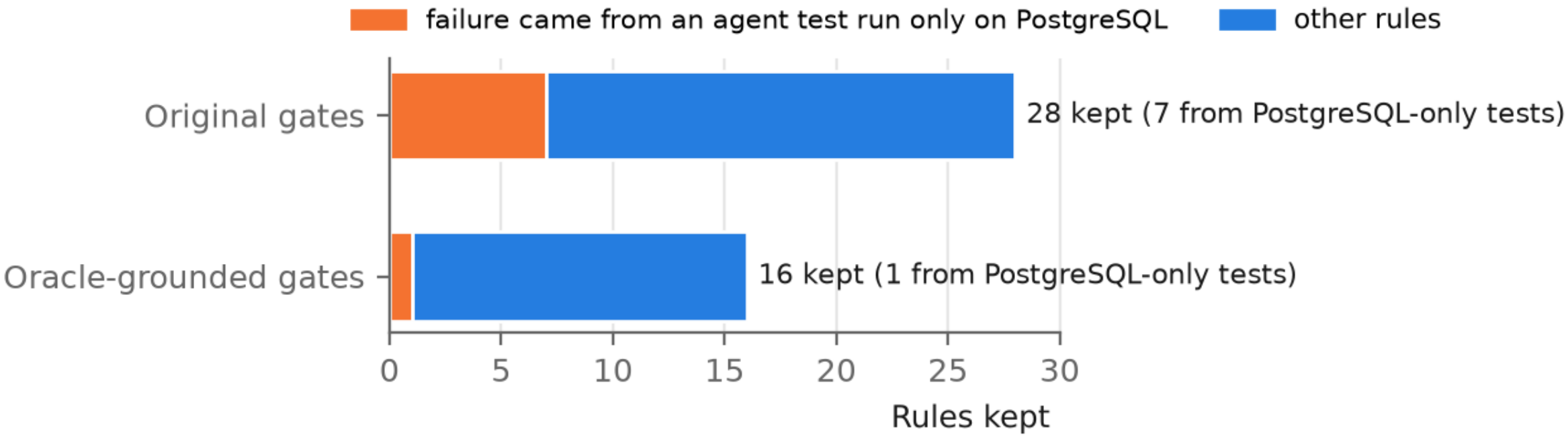

Fig. 9. Retained rules before and after verification against Oracle. Orange identifies rules originating in PostgreSQL-only test failures. The single remaining rule in this group underwent revision using trusted examples.

The pipeline proposed 34 rules. Its first checks accepted 30, including all nine for which reviewers found the automated check unsound. The report lists 28 retained rules and gives no reason for the two further exclusions.

Requiring Oracle evidence for failures seen only in tests and removing untrusted source units reduced the count from 28 to 18. A second stage verified that the test attached to each rule also accepted correct conversions. Sixteen rules met both requirements.

Of the 12 rules removed, six came from the seven with a questionable source. The report identifies one of the other six as a correct rule and gives no individual account of the remaining five. Both rules that reviewers judged incorrect left the set, although the report does not say whether either belonged to the seven. The team revised the surviving rule from that group using trusted units. Together, the two checks cost $0.013 (Table IV).

Table V relates the audit findings to each intended use. Table VI separates the variability of a new agent run from that of extracting rules twice from the same trace.

TABLE V. Suitability of the extracted information for different uses, based on a blind review of 70 cases.

| Use | Extracted evidence | Verdict |
| --- | --- | --- |
| Curation and evaluation | episode classes | The pipeline identified all eight episode classes correctly. |
| Prompt notes | rules as text | Requires a separate check for correctness. |
| Deterministic rules | rules with machine checks | For 7 of 16 rules, the check distinguished correct from incorrect code. |
| Judge | diagnoses | The diagnosis identified the failure class reliably but could name the wrong construct. |
| Few-shot examples | verified examples | Two of six met both criteria. A stub can install and reproduce the expected output. |

TABLE VI. Reproducibility across agent runs and repeated extraction from a fixed trace.

| Layer | Repeat run with the same settings | New extraction from the original trace |
| --- | --- | --- |
| Outcome, class, failure signature and cluster | 92–96% of units unchanged | — |
| Diagnoses (model) | 84% agree | 85% agree |
| Retained rules (model) | 11 of 23 recur | 13 of 19 kept |
| Rule wording | changes almost entirely | — |

Even the same trace, when data was retrieved again, resulted in a significantly different formulation. Comparing failure indicators, as well as the text itself, can help identify duplicate rules.

## *B. Prompt revisions on development and held-out files*

Over the course of approximately one month, the prompt grew from 155 lines in version P0 to 1,843 lines in version vF. Throughout the development process, every proposed change was documented, tested in the C2 environment, and subsequently either accepted or rejected. Intermediate versions are described in previous reports [1] and [2]. This comparison examines the two final versions.

With the rest of the configuration fixed, the agent ran P0 three times and vF five times on 33 of the 34 C2 files. The report lists 224 development units but gives neither the name of the omitted file nor the reason for its exclusion. Each prompt ran three times on the held-out corpus C3.

The evaluation covered 80 development units and 36 postponed units that produced printed output in Oracle. A successful conversion required acceptance by the validation harness and exact reproduction of the original output during replay. Figures 10 and 11 present the results for the development and held-out corpora, respectively. Each point corresponds to one execution of the migration workflow across the eligible units.

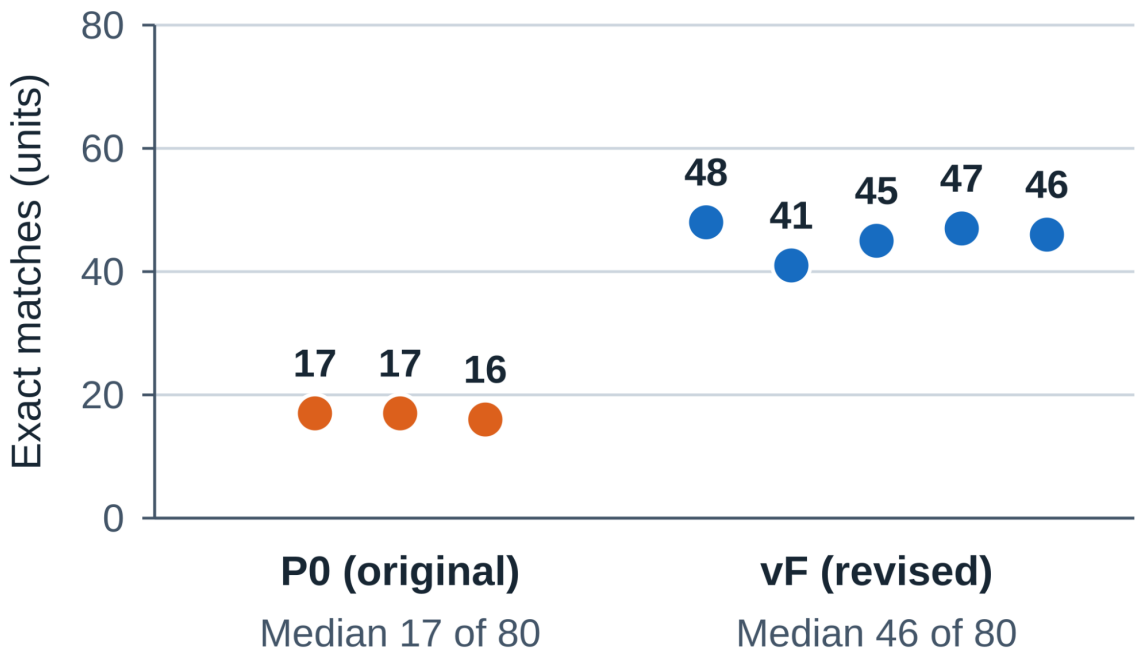

Fig. 10. Counts of accepted conversions matching Oracle output in each run. The comparison uses 80 development units and 36 held-out units that print results.

Figure 10 presents the results obtained with the original prompt (P0) and its revised version (vF) on the development corpus. Each point represents an independent run of the corresponding prompt.

Prompt revision increased the median success rate by 36.25 percentage points on the development corpus. On postponed files, the corresponding increase reached only 2.78 percentage points. This discrepancy raises concerns about the transferability of the improvements to previously unseen migration tasks. The available observations cannot establish how much of the difference originated from corpus-specific prompt adjustments.

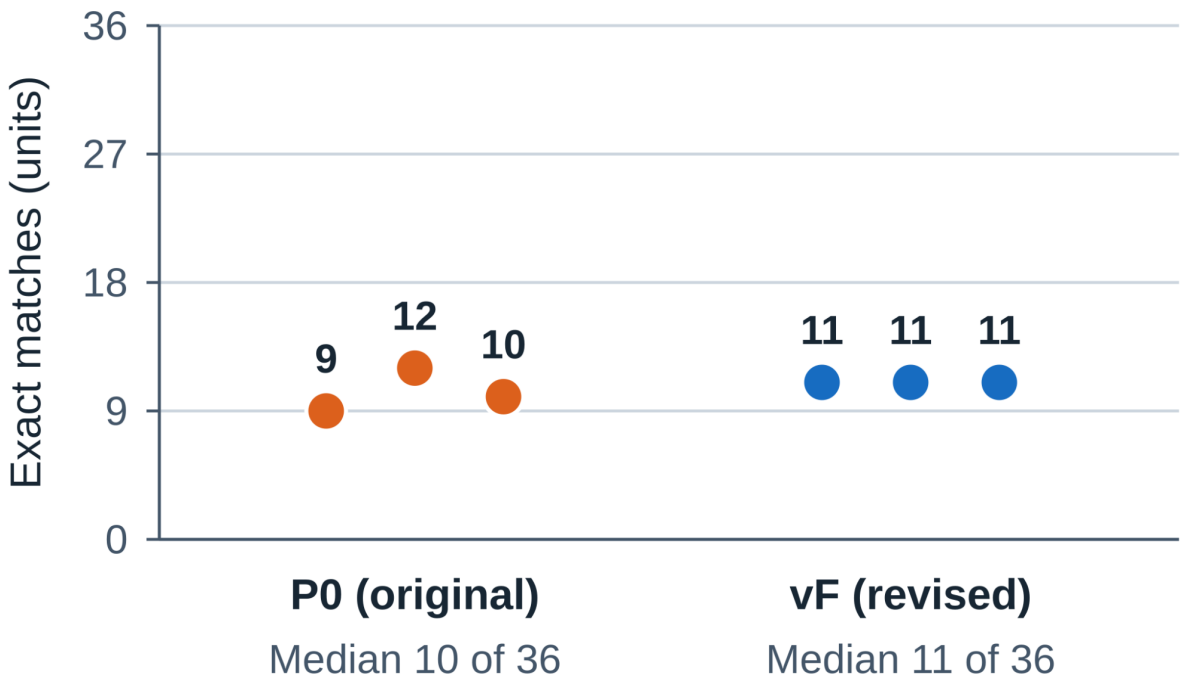

Fig. 11. Number of accepted conversions reproducing Oracle output exactly across 36 held-out units (C3) before and after prompt revision

**Development files.** Every vF run exceeded every P0 run. The median rose from 17 to 46 successes out of 80, a difference of 29 units or 36.25 percentage points.

In the second analysis, a decision was reached for each unit based on a majority vote across all runs for each query. Eleven units passed the check for both queries, 36 passed only for the vF query, and 5 passed only for the P0 query. The remaining 28 units did not pass the check for either query. These paired verdicts give 47 successes for vF and 16 for P0, a difference of 31 units (exact McNemar $p = 7.8 \times 10^{-7}$). The test concerns decisions adopted by a majority vote. A separate summary indicator is used for the difference between the medians of individual series.

**Postponed files.** On the same 36 units, P0 produced 9, 12 and 10 successes. Each vF run produced 11. The median increased by one unit, or 2.78 percentage points. The totals do not identify which units succeeded with both prompts, so this comparison remains descriptive.

**Prompt content.** Across 21 sections on coding conventions, vF contained 55 distinctive identifiers from development files. The prompt also reproduced 22 string literals and, in places, the expected output. Matches to C3 concerned only column names in the HR schema and generic variable names. P0 had few matches to either corpus. The available records cannot separate the contribution of this overlap from other causes of the performance gap.

Table VII reports a manual review of C3 under a broader eligibility criterion.

TABLE VII. MANUAL REVIEW OF C3 BY RUN.

| Held-out group | vF in each of three runs | P0, runs 1 / 2 / 3 |
| --- | --- | --- |
| Clean, 10 files | 11 / 6 | 7 / 10; 9 / 9; 8 / 10 |
| Expected exceptions, 8 files | 21 / 12 | 18 / 16; 20 / 15; 19 / 15 |

Each cell (Table VII) gives correct conversions followed by defects. The review excludes blocked or non-installable units, constructs without a PostgreSQL equivalent and originals that fail to compile in Oracle.

Each vF run contributed 50 units to the manual review. The P0 runs contributed 51, 53 and 52. The report gives no common subset across all six runs, so the manual review cannot supply the missing pairs in the strict comparison.

**Harness acceptance.** On the development files the harness accepted 117 conversions with P0 and 169 with vF. On C3 the corresponding totals were 45 and 43. These figures include units that print nothing. Subtracting the increase in exact matches from the increase in acceptances would mix two populations.

For a given prompt and run, let $A$ count accepted conversions of units that print output in Oracle. Of these, let $S$ count those that reproduce the output. The estimated false-discovery rate for this check is $\widehat{FDR} = \frac{A-S}{A}$ for $A > 0$. The reports omit $A$ for both eligible sets. Estimating false rejection would require checking the conversions that the harness rejected as well.

## VIII. RQ4 — Which Comparisons Do the Data Support?

Table VIII distinguishes between three types of results. Recorded pairs allow for a direct check. Summary indicators for the same cases provide a range of possible outcomes. Medians, calculated across a series of trials, characterize the difference without specifying individual paired results.

TABLE VIII. PAIRED TESTS, BOUNDS ACROSS FEASIBLE PAIRINGS AND PROPORTIONS FROM THE AUDIT. PLANNING ASSUMES 80% POWER, $\alpha = 0.05$ AND THE DISCORDANCE LEVELS IN APPENDIX A.

| Comparison | Observed counts | Result or 95% CI | Interpretation | Planned $n$ |
| --- | --- | --- | --- | --- |
| gpt-4o-mini vs gpt-5 | 35 vs 30 of 45 | $p$ from 0.0625 to 0.4244 | No pairing gives $p < 0.05$ | 160 (11 pp) |
| gpt-4o-mini vs gpt-5-mini | 35 vs 28 of 45 | $p$ from 0.015625 to 0.2478 | Holm result depends on pairing | 160 (11 pp) |
| gpt-5 vs gpt-5-mini | 30 vs 28 of 45 | $p$ from 0.5000 to 0.8601 | No pairing gives $p < 0.05$ | 160 (11 pp) |
| Agreement with execution | Best result, 35 of 45 | 77.8% [63.7–87.5%] | Upper limit under 90% | — |
| Retry vs One-shot (executability) | 13 / 0 discordant | $p = 2.4 \times 10^{-4}$ | Higher execution rate | — |
| Reflexion vs Retry (executability) | 3 / 2 discordant | $p = 1.0$, CI −5.0 to +7.6 pp | Uncertain benefit | 121 (8 pp), 312 (5 pp) |
| Semantic vs syntax loop | 73 vs 49 of 100 | $p$ from $1.19 \times 10^{-7}$ to 0.0088 | $p < 0.05$ for any pairing of judge verdicts | — |
| Original rules with a flagged source | 7 of 28 | 25.0% [12.7–43.4%] | Questionable origin | — |
| Flagged rules removed | 6 of 7 | 85.7% [48.7–97.4%] | One rule revised | — |
| vF vs P0, C2 majority verdicts | 36 vs 5 discordant | $p = 7.8 \times 10^{-7}$ | Paired by unit | — |
| vF vs P0, C3 run medians | 11 vs 10 of 36 | 1 more of 36 (+2.78 pp) | Descriptive only. Unit pairs unavailable. | 68 (15 pp), 155 (10 pp) |

In all three scoring passes, gpt-4o-mini had the highest observed agreement. In v2, gpt-5 and gpt-5-mini each matched 29 of 45 reference verdicts. In v3, only the comparison between 35 and 28 agreements could meet Holm’s first threshold, $\frac{0.05}{3}$. The result depends on the number of shared successes. For these two judges, between 18 and 28 of the 45 cases could have yielded agreement with the reference for both models. At 28 shared successes, the discordant counts are 7 and 0, giving $p = 0.015625$. At 18, they are 17 and 10, giving $p \approx 0.2478$. Both arrangements fit the published totals. The missing pairings therefore prevent a reliable ranking. In the pilot study, equal weight was assigned to each group based on size, whereas in the main experiment, small objects accounted for 70 out of 87 cases. Both intervals obtained in the pilot study include zero. The results do not allow for a definitive determination of the impact of changing the sample composition.

For paired testing of deferred prompts, it is necessary to obtain a decision for each relevant element for both prompts, following the majority rule applied during stage C2. At 20% discordance, differences of 15 and 10 percentage points would require about 68 and 155 independent pairs, respectively (Appendix A).

## IX. RQ5 — What Can a Claims-Only Monitor Detect?

Five observations from [3] and [4] illustrate how the choice of signal constrains detection (Table IX). In none of these studies is it established that the full distributions of observed sequences are identical across different periods, as required by Proposition 2.

In the retail application, the agent reported 34 completed tasks. The database lacked the corresponding state for eight of them. The resulting UCR was 23.5% (95% Wilson interval 12.4–40.0%). The other applications concern different decisions and supply no directly comparable estimate.

During the outreach process, every request returned an HTTP 200 status code, even as the proportion of unsupported assertions increased from zero to one. For the announced releases, an examination of the first 20 results revealed changes that disrupted the execution of the corresponding tasks. An erroneous change could have gone unnoticed had it not affected these specific results.

TABLE IX. MONITORING EVIDENCE FROM [3] AND [4] INTERPRETED USING THE DECISION MODEL IN SECTION III.

| Application (source) | Signal | Reported result | Independent observation | In the model |
| --- | --- | --- | --- | --- |
| Outreach with four agents [3, Sec. VIII-B] | HTTP status | every call returned 200 | Unsupported claims rose from 0 to 1.00 as a fraction of all successes. Drift in all five trials. | Illustrates a possible blind spot |
| Automation [3, Sec. VIII-D, Fig. 16] | integral drift index | 0.05 | 30% of success claims unbacked | Illustrates a possible blind spot |
| Retail agent [3, Sec. VIII-B] | agent’s success claim | Agent reported 34 successes | 8 without a matching database state | Self-report, Eq. (7) |
| Coding agent [3, Secs. VI-H and VI-J] | release announcement | Monitor treated a fault as a planned change | Checks on the first 20 tasks blocked all 4 faulty changes and accepted 15 valid ones. A false hotfix passed when observed outcomes remained intact. | Illustrates a possible blind spot |
| Platform evaluation [3, Sec. VIII-D] | integral (composite) score | First place in 21 of 23 and 60 of 60 scenarios using generator telemetry | Detection $F_1 = 0.85$ versus 0.89 with a fixed threshold | Different ranking criteria |

Testing this same mechanism in the context of a migration would have required obtaining a new sample of successful conversions for each release, followed by independent execution within Oracle. The five observations cited above pertain to other applications.

## X. DISCUSSION OF EVIDENCE SELECTION

A mistaken conclusion at the start of an inspection may force an engineer to conduct a re-examination. A rule retained in a agent’s memory can influence many subsequent decisions. This disparity in impact provides a practical rationale for varying the intensity of an inspection based on the decision being made. If a test written by the agent itself is a single evidence of a failure, re-running that test with the same input data may reveal an erroneous expectation within it. During the rule verification process, additional checks led to the removal of six rules with questionable sources, as well as the revision of a seventh rule.

A prompt evaluation needs new files and an independent reference. Recording the harness judgment and the reference outcome together for each eligible unit would make it possible to estimate the error rate among accepted results. The record should also identify each excluded unit and explain its exclusion.

Category C1 judges most frequently expressed disagreement with the execution of an action, rejecting a successful conversion. Their decisions can help prioritize cases for further review [2]. A rejection requires verification before it can serve as a training example. A similar safeguard applies to the error explanation provided by the agent. Compared to direct feedback, retaining such an explanation yielded another successful execution outcome, though it resulted in a 22.86% increase in token consumption. The usage of paired intervals also allows for a reduction in performance metrics.

The sample for an outcome audit must come from the relevant accepted population. Of 1,802 C1 pairs, only 76 reached differential execution and 45 yielded conclusive comparisons. For an anticipated error rate of 0.20, a 95% margin of $\pm 0.07$ calls for about 126 independent accepted units. Shared dependencies within files may increase this requirement.

In the automation example, an overall drift index of 0.05 accompanied a 30% share of unsupported claims (Table IX). Reporting the UCR alongside the composite score makes this discrepancy visible. When comparing methods, recording both divergent values serves a similar purpose. If only general figures are available, the range of possible $p$-values shows which conclusions depend on the missing pairs.

## XI. TEST SELECTION ON SYNTHETIC POSTGRESQL FUNCTIONS

**Place of testing.** In several solutions presented in Table I, passing a test is considered evidence. This evidence is valid only provided that the expected result is correct and the input data trigger the behavior under investigation. Both of these limitations are highlighted in Section V-A, as well as in the discussion regarding benchmark quality in Section XII. A registered follow-up separates the two factors in a 2×2 design. TRAIN mutants guide selection only (Table X), detection is scored on EVAL mutants. The expected result comes either from an LLM that reads the Oracle original or from executing the original on a disposable Oracle schema. Test selection takes either the first six admissible tests in a fixed hash order (B) or six tests chosen greedily to kill the most TRAIN mutants (M). Detection is scored only on EVAL mutants, whose sites never inform selection.

**Question and contrast.** The subsequent discussion examines how the source of the expected outcome and mutation-driven selection influence the detection of behavioral defects and deviations from correct transformations. Panel A applies single-point mutations to a reviewed correct conversion P* of each unit. Panel B scores the fixed-run conversions P, where rejecting a correct conversion counts as a false failure. The primary contrast is TEST_T3 − TEST_T1 on C3, expressed as the share of confirmed EVAL mutants detected, with a 95% interval from 10,000 bootstrap resamples of file clusters. The TEST_ prefix distinguishes these arms from the prompt variants in Section VII-A.

TABLE X. REGISTERED T0–T3 DESIGN.

| Arm | Expected result | Test selection | Role |
| --- | --- | --- | --- |
| TEST_T0 | LLM, from the Oracle original | B: first six by hash | Current practice |
| TEST_T1 | Oracle execution | B: first six by hash | Reference baseline |
| TEST_T2 | LLM, from the Oracle original | M: greedy on TRAIN | Selection alone |
| TEST_T3 | Oracle execution | M: greedy on TRAIN | Combined; primary contrast with TEST_T1 |

**Test selection.** The experiment compares two methods of selecting six test cases from ten candidates available for each function. Baseline Test Selection (B) selects the first six candidates according to a deterministic hash-based ordering. Mutation-Guided Test Selection (M), employing a greedy algorithm, selects at each step the test case that detects the largest number of previously undetected TRAIN mutants. The baseline ordering resolves ties and determines the remaining selections when no further improvement is possible. Both methods use the same test budget, allowing a direct comparison of their detection capabilities on EVAL mutants.

**Conditions.** The follow-up requires:

- (i) manifests and originals for C1–C3, the conversions P, a reviewed P* and the schema and initial data for each unit, together with an independent holdout;
- (ii) a disposable Oracle test schema and an isolated PostgreSQL 17 cluster;
- (iii) an authorised model and budget for the LLM expectations, with prompts fixed before any run;
- (iv) a pilot on C2, after which the protocol, seeds and analysis are locked before any C3 outcome is seen;
- (v) at least ten independent file clusters in C3. With fewer clusters the analysis is descriptive and adds leave-one-cluster-out estimates.

Appendix A gives the planning sizes for paired comparisons.

**Synthetic experiment.** The portion of the testing system concerning PostgreSQL was evaluated using 12 synthetic subroutines written in PL/pgSQL, created specifically for this experiment. For each subroutine, ten sets of input data were prepared, along with a small table where necessary. Expected results (reference values) were obtained by executing the original (unmodified) subroutine twice within a “clean” database. Since neither an oracle nor LLMs were used in the experiment, it pertains exclusively to the test selection process. Out of 89 point mutants, 86 differed from the reference version on at least one input dataset. Both B and M detected 40 of the 46 evaluation mutants (87.0%). Although the overall detection rates were identical, the methods differed in four individual cases (Table XI). Across 50 alternative seeds the difference ranged from −6.7 to 9.1 points. With six of ten inputs already in B, selection has little room to help. The result describes the instrument on small input pools and carries no information about the conversions in Table II or about the source of the expected result.

TABLE XI. Synthetic experiment on PostgreSQL 17.11 with expected results from the unmutated routine. No Oracle or LLM took part.

| Quantity | Value |
| --- | --- |
| Routines; candidate inputs per routine | 12; 10 |
| Single-point mutants (with a witness in the pool) | 89 (86) |
| Confirmed EVAL mutants | 46 |
| Detected by B, first six tests by hash | 40 (87.0%) |
| Detected by M, six tests greedy on TRAIN | 40 (87.0%) |
| M − B, 95% cluster-bootstrap interval | 0.0 pp (−5.7 to 7.3) |
| Discordant mutants, B only / M only; exact McNemar p | 2 / 2; 1.00 |
| M − B, leave-one-routine-out range | −2.3 to 2.5 pp |
| M − B over 50 alternative seeds, range | −6.7 to 9.1 pp |
| Scoring-rule fixture checks passed | 26 of 26 |
| Executions; median time per call | 2,020; 6.1 ms |

**Scoring rules and reporting.** Specific checks within the test fixture confirmed the evaluation rules. A test with an incorrect expected result is never considered to have killed a mutant, while unstable or timed-out runs are classified as inconclusive. A mutant lacking a counterexample is labeled “unknown” rather than “survived”, and mutants that fail to compile are reported separately from behavioral failures. The full experiment on C1–C3, involving oracle reproduction, will be published in a separate paper. None of its results are included in this audit.

## XII. Threats to Validity

**Study design.** The six migration studies differ in terms of timing, data corpus, model, and test environment version. Each study addresses a specific decision, making the generalized effect difficult to interpret. Previous publications present decision-making outcomes and query history [1], [2], as well as observational data collected during monitoring [3], [4].

**Available records.** Laboratory reports and summary files serve as the basis for the analysis. The threshold values presented in Table VIII describe the impact of omitting individual pairs, without the need to reconstruct the original observations. The evaluation protocol specifies only a single decision for each pair and leaves certain parameters of the reasoning model undefined (Section IV-A). Consequently, it does not allow for the assessment of decision variability.

**Reference quality.** Differential execution checks only the behavior manifested by the given input data. Sparse input data may leave a defect hidden. The handling of view metadata, described in Section V-A, demonstrates how a comparison tool can also report a false failure. The empirical estimation of the False Discovery Rate (FDR) depends on the benchmark $g$. Comparing prompts further narrows the scope to only those elements that involve printed output. A registered follow-up study, described in Section XI, tests this limitation by introducing modifications to the conversions under consideration.

**Rule review.** Two LLMs analyzed 70 cases. Favoring one of the evaluators in nine disputed instances may have influenced the classification results. Human review would have allowed for an independent assessment of the cause of each error, as well as the validity of the rule derived from it. The audit did not examine how the reuse of a questionable rule affects the execution of subsequent tasks.

**Dependence.** Procedures within a file can share code, data, and schema definitions. Tests and intervals are treated as independent units. Resampling files while preserving their associated results allows for the accounting of clustering. During analysis, repeated runs of a specific unit are considered only when generating aggregated data for that unit or run.

**Selection and overlap.** Only 87 of 210 sampled pairs had a locally executable PostgreSQL reference. The resulting emphasis on simpler cases may help explain the initial pass rate of 81.6%. In C4, the large share of fragments increased reliance on the judge. C2 and C3 both contain public examples, which may differ in difficulty or prior exposure during model training. The study cannot isolate those effects from prompt revision.

**Scope of the model.** Proposition 1 describes the composition of the accepted set. Proposition 2 concerns a monitor with access only to claim sequences. Neither result predicts the later cost of a mistaken decision.

## XIII. Conclusion

The audit links each decision to the evidence that served as its basis, the scope of the independent verification, and any errors that such verification might have uncovered. In six studies focused on migration, the same positive conclusion led to different outcomes regarding code execution, the training process, and subsequent monitoring.

In 45 cases where a final decision was reached, each of the three judges expressed opposition to the decision’s implementation in 10–17 instances. According to another criterion, 73–85% of the cases deemed successful received approval from the judges. The first metric reflects a divergence of opinion, while the second indicates the extent to which the outcome relied on the judge’s decision. To assess the risk of erroneous approval, it is necessary to examine the specific cases that were approved.

Thanks to execution feedback, the PostgreSQL system successfully performed 84 out of 87 transformations, while retaining all 71 of the original successful results. Adding a textual diagnosis increased the total number of successful transformations to 85, with token consumption rising by approximately 23%. A comparison of the results provides no clear evidence that this approach is superior to direct feedback.

Checking the origin of experience-derived rules led to six removals and one revision among seven flagged cases. Prompt revision increased the median count of exact matches from 17 to 46 on 80 development units. On 36 held-out units the median rose from 10 to 11, a descriptive difference of one.

The available summary indicators allow for some comparisons to be made on a more sound basis than others. An increase in the number of a judge’s favorable decisions from 49 to 73 meets the 5% threshold (without accounting for adjustments), regardless of the comparison method used. At the same time, this analysis does not make it possible to definitively determine the relative performance of the three judges. In the retail application, 8 out of 34 success notifications were not confirmed in the database. A monitoring system that relies only on such notifications cannot detect a change in this proportion, provided that the distribution of the observed sequences remains constant.

Businesses can use the findings to focus verification efforts on decisions whose consequences extend beyond the immediate task. Before an agent reuses a repair across multiple procedures, for example, a migration team can check whether the original and converted procedures update the same records and leave unrelated data intact. For researchers, the framework separates the evidence behind an agent’s decision from the independent observation of its outcome. This distinction helps determine whether a revised agent performs the task more reliably or simply passes the evaluation more often.

For further comparison, approximately 160 independent execution units (for evaluation by judges) will be required, assuming an 11-point difference and a 25% disagreement rate. In the case of prompts, assuming a 10-point difference and a 20% disagreement rate, approximately 155 independent units are needed—each consisting of both an obtained (accepted) result and a reference result. A sample of accepted conversions for Oracle reproduction in future releases will extend the audit to the deployed migration agent. A documented follow-up (Section XI) will compare expected results—generated by an LLM and based on an Oracle—under both baseline and mutation-driven test selection; this will be presented separately. In the PostgreSQL synthetic procedures, both selection rules identified an identical proportion of mutants.

## Appendix A. Sample-size calculations

Assuming a probability of agreement of 0.70, the estimated sample size for a 95% confidence interval with a margin of error of $\pm 0.07$ and $\pm 0.05$ is 165 and 323 independent cases, respectively. For an expected UCR (discrepancy rate) of 0.20, the same calculation yields 126 independently verified claims, given a margin of error of $\pm 0.07$. The paired calculations assume a single two-sided comparison at $\alpha = 0.05$ with 80% power. Detecting an 11-point difference takes about 128, 160 or 193 independent pairs when discordance reaches 20%, 25% or 30%, respectively. At 10% discordance the estimates for 8- and 5-point differences are 121 and 312 pairs. At 20% discordance the estimates for 15- and 10-point differences are 68 and 155 pairs. The accompanying script stats.py implements these approximations.

## Declaration on Generative AI

The authors used Claude (Anthropic) for coding assistance and reviewed the resulting code.

The authors used ChatGPT (OpenAI) for language editing and editorial review. They verified the revised text and take full responsibility for the code and the content of this paper.